\documentclass[aps,prl,reprint,nofootinbib,amsmath,amssymb,longbibliography,floatfix]{revtex4-2}
\usepackage{float}
\usepackage{graphicx,xcolor,bm}
\usepackage{hyperref}
\hypersetup{colorlinks=true,allcolors=blue!65!black,
  pdftitle={Same energy, different fate: gravitational-wave phase shifts the threshold for inflation},
  pdfauthor={Mayukh R. Gangopadhyay and Grant J. Mathews}}
\newcommand{\Mpl}{M_{\rm Pl}}
\newcommand{\Hi}{H_{\rm i}}
\newcommand{\Hinf}{H_\infty}
\newcommand{\Ric}{{}^{(3)}\!R}
\newcommand{\C}{\mathcal C}
\newcommand{\e}{\mathrm{e}}
\newcommand{\dN}{\delta N}

\begin{document}
\title{Gravitational-wave phase: a hidden initial condition for cosmic inflation}

\author{Mayukh R.\ Gangopadhyay}
\email{mayukhraj.g@vit.ac.in}
\thanks{(Corresponding author)}
\affiliation{Department of Physics, School of Advanced Sciences, Vellore Institute of Technology (VIT), Chennai Campus, Chennai 600127, Tamil Nadu, India}

\author{Grant J.\ Mathews}
\email{gmathews@nd.edu}
\affiliation{Center for Astrophysics, Department of Physics and Astronomy, University of Notre Dame, Notre Dame, IN 46556, USA}
\date{\today}

\begin{abstract}
Two universes with the same energy at every point can inflate differently, depending on their gravitational-wave phase. We build twins whose data agree pointwise in every term of the Hamiltonian constraint and differ only in this phase. In 36 three-dimensional realizations of Starobinsky inflation, the phase moves the starting field that a Hubble-sized region needs for 60 e-folds by up to $3.1\times10^{-2}\,\Mpl$. For a short plateau ending in a cliff, the center of one twin inflates for 60 e-folds, the other for only 2. The phase is thus an initial condition on the same footing as the energy budget.

\end{abstract}

\maketitle

\textit{\underline{Introduction:}} Inflation explains why the universe we observe is so flat and so uniform, but only if some region of the early universe begins to inflate and keeps going for about sixty e-folds \cite{Guth1981,Linde1982,AlbrechtSteinhardt1982,Starobinsky1980}. Whether this happens depends on how the universe began. Its initial state was most likely far from uniform, with an inflaton field that was moving and uneven, and with strong gravitational waves everywhere.

How inflation begins is now studied with full simulations in general relativity \cite{East2016,Clough2017,Clough2018,Aurrekoetxea2020,JoanaClesse2021,CormanEast2023,Joana2024,Elley2025,Giannadakis2026,Aurrekoetxea2025}. These simulations describe their initial state by its energy budget, that is, by how much of the initial expansion is carried by the potential of the field, by its motion and gradients, and by gravitational waves, sometimes with a condition such as equipartition among them \cite{Giannadakis2026}. However, the implicit assumption has been that, for a given potential, the initial energy budget decides the outcome.

There is a simple reason to doubt this. A gravitational wave behaves like an oscillator. Part of its energy sits in the stretching of space and shows up as spatial curvature. The rest determines how fast that stretching changes. It shows up as shear. Two waves can have the same stretch and the same shear, and so the same energy at every point, while moving in opposite directions. One is relaxing and converting curvature into shear while the other is still stretching and turning shear into curvature.

This matters because the two forms of energy act differently on the expansion. For observers normal to the slicing, the local expansion rate $H$ obeys
\begin{equation}
\dot H+H^2=\tfrac13\left(V-\Pi^2-S\right),
\label{eq:ray}
\end{equation}
where $V$ is the inflaton potential, $\Pi$ the speed of the field, and $S=A_{ij}A^{ij}$ the square of the shear. Shear brakes the expansion, while curvature does not enter at all. A wave that pours energy into shear therefore slows the universe down. A slower expansion means less friction on the inflaton, whose speed obeys $\dot\Pi+3H\Pi=D^2\phi-V_{,\phi}$. So a field that starts out rolling downhill slides further along the potential and is left with less inflation ahead of it.

The effect of this phase has not been isolated before. Simulations have compared small- and large-field models with inhomogeneities in the field and the extrinsic curvature \cite{Clough2017}, added large tensor perturbations placed entirely in the rate of change on a flat conformal metric \cite{Clough2018}, started from conformally curved metrics whose waves sit entirely in a curved metric that is not yet changing \cite{IkedaYooNambu2015,Joana2024}, and identified a critical tensor-to-scalar ratio above which inflation survives order-unity inhomogeneities \cite{Giannadakis2026}. These studies vary the size and kind of inhomogeneity, that is, the budget. However, when they include gravitational waves, they fix the phase at one extreme. None compares states with the same budget at every point but opposite phase. For the inflaton, the relative phase of field and momentum perturbations is known to matter \cite{Elley2025}.

In this Letter, we isolate the phase of the gravitational waves exactly. We build pairs of universes, which we call twins, that are identical at every point in the geometry of space, the expansion rate, the field and its speed, and the amount of shear, so every term of the energy budget is the same everywhere. The only difference is the direction in which the waves are moving. A single number at each point, $\C=A^{ij}\Ric_{ij}$, the overlap between the shear and the curvature of space, measures on our slicing which way the energy is flowing, and it has opposite signs in the two twins. We follow both twins in full three-dimensional simulations and ask the simple question: do they inflate for the same length of time?
 \emph{They do not.}

 In Starobinsky inflation \cite{Starobinsky1980}, the twin whose waves turn curvature into shear inflates for about one e-fold less at every point. A common robustness criterion is that a Hubble-sized region inflate for 60 e-folds. We have run 36 three-dimensional realizations with random phases. The twins need starting fields up to $3.1\times10^{-2}\,\Mpl$ apart for such a region to reach 60 e-folds, and the gap tracks the box average of $\C$.

However, at one shared starting field, one twin passes this test while the other fails it. The shift grows on shorter plateaus, and where the plateau ends in a cliff, the central observer of one twin inflates for 60 e-folds and that of the other for only 2, as a direct count in full general relativity confirms. 

Our claim is precise: two states on a constant-mean-curvature slice, equal in every energy term at every point but with opposite wave phase, inflate differently.
Thus the wave phase acts as an additional necessary initial condition.

\textit{\underline{The twin universes:}} We set the reduced Planck mass $\Mpl$ and the Hubble rate on the plateau, $\Hinf$, to unity, the lapse to unity and the shift to zero; the energy exchange of the waves is then governed by
\begin{equation}
\dot S=-6HS+2A^{ij}\left(\Ric_{ij}-D_i\phi\,D_j\phi\right),
\label{eq:Sdot}
\end{equation}
whose source on a slice with a uniform field is twice
\begin{equation}
\C=A^{ij}\,\Ric_{ij}.
\label{eq:C}
\end{equation}
Here $A_{ij}$ and $\Ric_{ij}$ are the traceless extrinsic curvature and the Ricci tensor of the initial slice. We always evaluate $\C$ on the constant-mean-curvature slice on which the data are posed. There the momentum constraint gives $D_jA^{ij}=0$, and the curvature changes as $\partial_t\Ric=-2H\,\Ric+2\C$. So $\C$ leaves the curvature part $-\Ric/2$ of the energy budget at exactly the rate at which it enters the shear part $S/2$. The budget does not depend upon the phase; only the split between curvature and shear does. This coupling is standard in anisotropic cosmology \cite{WainwrightEllis1997,EllisVanElst1999}. 

What is new here is to use $\C$ as a control parameter at fixed energy. Neither that split nor $\C$ is invariant under a change of slicing, and gravitational-wave energy has no local definition, so we use $\C$ as a diagnostic of the phase for this construction, not as a local energy flux. By energy we always mean the terms of the Hamiltonian constraint on this slice.

\begin{figure*}[t]
\centering
\includegraphics[width=\textwidth]{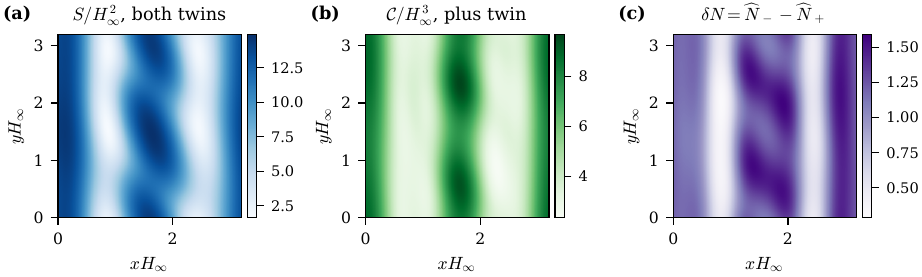}
\caption{A spatial slice through the primary pair of twins. (a)~Gravitational-wave energy (squared shear $S$) on the initial slice, identical for both twins. (b)~The exchange rate $\C$ for the plus twin; the minus twin has exactly $-\C$ at every point. (c)~The difference in the duration of inflation, $\dN=\widehat N_--\widehat N_+$, for every observer of the $48^3$ grid.}
\label{fig:maps}
\end{figure*}

We build the twins with the conformal method \cite{Lichnerowicz1944,York1973,Cook2000}. The initial slice has constant mean curvature $K=-3\Hi$, a uniform field $\phi_{\rm i}$ and a uniform momentum $\Pi_{\rm i}<0$, so the inflaton is rolling down the plateau everywhere. The three-metric is $\gamma_{ij}=\psi^4\bar\gamma_{ij}$, with the curved conformal metric and traceless extrinsic curvature
\begin{equation}
\bar\gamma_{ij}=\operatorname{diag}\!\left(1,\e^{2P},\e^{-2P}\right),\quad A_{ij}=\pm\,b\,\psi^{-2}\,T_{ij}.
\label{eq:twins}
\end{equation}
Here $P=p\cos (ku)$ is a standing wave of strain $p$ in a periodic box of side $L=2\pi/k$, with $u=x-L/2$, and $T^{ij}$ is transverse and traceless on $\bar\gamma_{ij}$. $T$ also adds two waves along diagonals of the box, which make the data fully three-dimensional (\hyperref[endmtr]{End Matter}). The momentum constraint is linear in $A_{ij}$, and the Lichnerowicz equation contains only $b^2$, so both signs solve the constraints with the same conformal factor $\psi$. The twins therefore agree in $\gamma_{ij}$, $\phi$, $\Pi$, $H$, $S$ and $\Ric$ at every point, and so in every term of $3H^2=V+\Pi^2/2+S/2+D_i\phi D^i\phi/2-\Ric/2$, but not in the sign of $\C$. No relabelling of points maps one onto the other, because $\int\!\sqrt\gamma\,\C\,d^3x$ changes sign, and they are not time reverses of each other, because $K$ and $\Pi$ keep their signs.

Our primary pair uses the Starobinsky potential $V=3(1-\e^{-\sqrt{2/3}\,\phi})^2$ \cite{Starobinsky1980}, a box with $L\Hinf=3.2$, strain $p=0.55$ and $\Hi=2\Hinf$, with $b$ and $\Pi_{\rm i}$ fixed by a proper volume $L^3$ and a shear fraction $\langle S\rangle/(\langle S\rangle+\Pi_{\rm i}^2)=0.55$. At $\phi_{\rm i}=6.14329$, a homogeneous Bianchi~I universe \cite{WainwrightEllis1997,Park2025} with the same $\Hi$ and shear fraction inflates for exactly 60 e-folds. The potential supplies only $25$ per cent of the initial budget, so the initial conditions are far from inflation. For the plus twin $\C$ is positive everywhere, between $2.1$ and $9.7$.

The first difference between the twins follows analytically. Write $\Delta X=X_+-X_-$. On the initial slice $\Delta\phi$, $\Delta\Pi$, $\Delta H$ and $\Delta S$ vanish, and with a uniform field Eq.~\eqref{eq:Sdot} gives $\dot S_\pm=-6HS\pm2\C$, so $\Delta S=4\C t+O(t^2)$. Equation~\eqref{eq:ray} then gives $\Delta\dot H=-\Delta S/3$, so $\Delta H=-\tfrac23\C t^2$, and the Klein--Gordon equation gives $\Delta\dot\Pi=-3\Pi_{\rm i}\Delta H$, so $\Delta\Pi=\tfrac23\Pi_{\rm i}\C t^3$ and
\begin{equation}
\Delta\phi=\tfrac16\,\Pi_{\rm i}\,\C\,t^4+O(t^5).
\label{eq:fourth}
\end{equation}
Since $\Pi_{\rm i}<0$, the plus twin, with $\C>0$, falls further. This expansion holds only for $t\ll1/\Hi$; the shifts below come from the full evolutions.


\textit{\underline{The simulations:}} We evolve both twin universes with two independent codes: GRTeclyn \cite{GRTeclyn}, which solves the CCZ4 equations \cite{Alic2012} with finite differences, and a pseudo-spectral solver of the ADM equations written for this work. Both use geodesic normal coordinates, so every grid point is an observer carried along by the expansion. Each observer starts out decelerating. For each simulation we count the e-folds of local volume expansion from the last onset of acceleration. That is the last time before a matching time $t_{\rm m}$ at which the right side of Eq.~\eqref{eq:ray} turns positive; any earlier expansion, including an accelerated stretch that ended again, is not counted. At $t_{\rm m}$ the waves have died away, and we continue the observer with the flat homogeneous solution that has the same field and field velocity, up to $\epsilon_H=1$. The total,
\begin{equation}
\widehat N=\tfrac13\ln\bigl[\sqrt{\gamma(t_{\rm m})}/\sqrt{\gamma(t_{\rm on})}\bigr]+N_{\rm FLRW}\bigl(\phi(t_{\rm m}),\Pi(t_{\rm m})\bigr),
\label{eq:N}
\end{equation}
is the duration of inflation for that observer. We write $\dN=\widehat N_--\widehat N_+$.

\begin{figure}[t]
\centering
\includegraphics[width=\columnwidth]{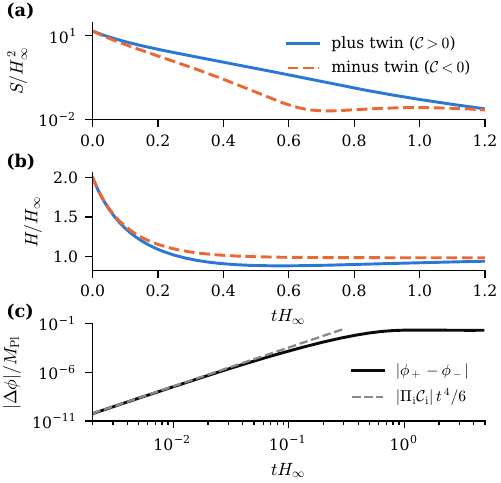}
\caption{The observer at the center of the box during the first Hubble time. (a)~Squared shear. (b)~Local Hubble rate. (c)~Difference in the field between the twins, on logarithmic axes, with the analytic early-time law of Eq.~\eqref{eq:fourth} given by the dashed line.}
\label{fig:histories}
\end{figure}

\textit{\underline{Results:}} Panels (a) and (b) of Fig.~\ref{fig:maps} illustrate the whole difference between the twins: the shear in (a) is the same for both, while $\C$ in (b) flips sign. Panel (c) is the outcome. The minus twin inflates longer at every single point, by $0.29$ to $1.63$ e-folds with a proper-volume mean of $1.10$, and the shift is largest where $\C$ is largest. At the center $\widehat N_+=59.860$ and $\widehat N_-=61.053$, so $\dN=1.193$, and the two codes agree on both durations and on the shift to $3\times10^{-4}$ e-folds.

Figure~\ref{fig:histories} shows why the twin universes differ for the central observer. In panel (a) the plus twin's shear decays slowly, because its wave keeps drawing energy out of the curvature, while the minus twin's shear almost vanishes near $t\approx0.7/\Hinf$, when its wave reaches its turning point. Shear brakes the expansion, so in panel (b) the plus twin's Hubble rate falls lower. Less Hubble friction lets its field roll further, and panel (c) measures that head start. It begins, as Eq.~\eqref{eq:fourth} predicts, with a spatial pattern that our simulations reproduce with a correlation above $0.99999$, and freezes at $0.02076\,\Mpl$ once the waves have faded. The remaining duration grows by about $51$ e-folds per $\Mpl$, so this head start costs about one e-fold. The whole effect is produced in the first Hubble time and then carried by the field.

\begin{figure*}[t]
\centering
\includegraphics[width=\textwidth]{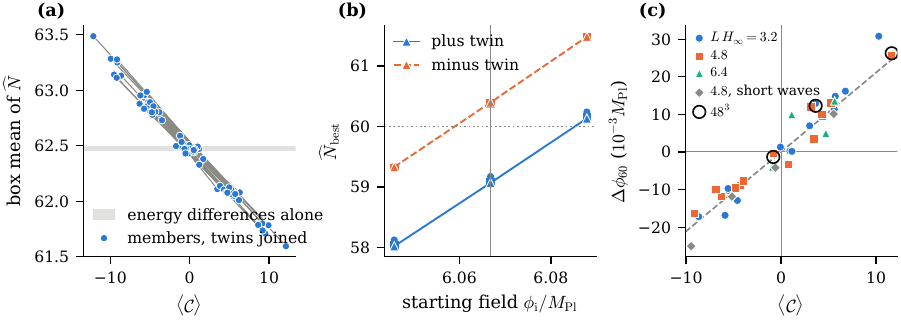}
\caption{Random phases at fixed energy on the Starobinsky plateau. (a)~Box-averaged duration of the 64 universes (32 twin pairs) against their box-averaged $\C$, twins joined; the gray band is the spread their small energy differences would give alone. (b)~Duration reached throughout the best Hubble-sized ball against the starting field, for both twins of one realization, on $24^3$ (circles), $32^3$ (squares) and $48^3$ (triangles) grids. (c)~Threshold shift $\Delta\phi_{60}=\phi_{60,+}-\phi_{60,-}$ against $\langle\C\rangle$ of the plus twin for 36 realizations in four ensembles (\hyperref[endmtr]{End Matter}); open symbols are $48^3$ checks, and the dashed line is the fit through the origin to the first 16 realizations.}
\label{fig:threshold}
\end{figure*}

\begin{figure}[!tb]
\centering
\includegraphics[width=\columnwidth]{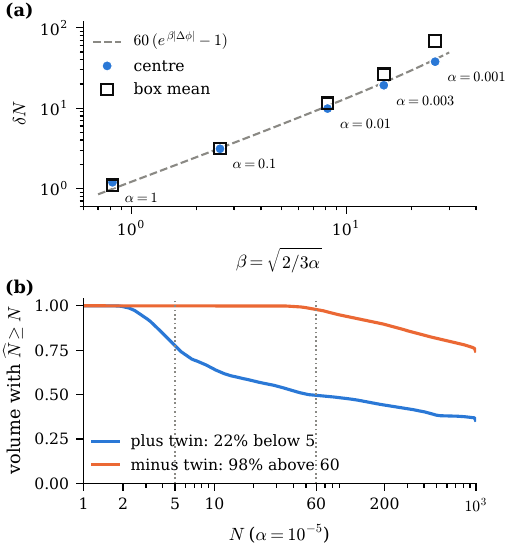}
\caption{(a)~The shift $\dN$ at the center (dots) and averaged over the box (squares) for $\alpha$-attractor plateaus from $\alpha=1$ (Starobinsky) to $\alpha=0.001$, against the steepness $\beta=\sqrt{2/3\alpha}$; the dashed curve is $60\,(\e^{\beta|\Delta\phi|}-1)$. (b)~Share of the volume that inflates for at least $N$ e-folds on a plateau that ends in a cliff, $\alpha=10^{-5}$; dotted lines mark 5 and 60 e-folds.}
\label{fig:alpha}
\end{figure}

Figure~\ref{fig:threshold} is the main result of this Letter. Panel (a) holds the energy fixed and varies only the phase: six standing waves (\hyperref[endmtr]{End Matter}), each starting either growing or shrinking, give $2^6=64$ universes, or 32 twin pairs, with the same field, conformal metric and shear fraction. Their durations spread from $61.6$ to $63.5$ e-folds and line up with $\langle\C\rangle$ with a correlation of $-0.99$ (95 per cent interval $-0.996$ to $-0.990$). Bianchi~I universes with the members' kinetic and shear content vary by only $0.04$ e-folds, the gray band.  Thus,  energy explains almost none of the spread. A one-line rule, $\widehat N=\bar N-\kappa\langle\C\rangle$, calibrated beforehand on two hand-built pairs that are not part of the ensemble, places every member to within $0.16$ e-folds.

Panels (b) and (c) turn this into the test used in robustness studies \cite{Clough2018,Elley2025,Giannadakis2026}.  That is, we address the question:  Does a region one Hubble length across inflate for at least 60 e-folds at every point? For each starting field we find the best ball of proper radius $1/\Hi$, the one whose least-inflating point lasts longest, and so the threshold field $\phi_{60}$ of each twin. We do this for 36 independent realizations in four ensembles that differ in box size and wavelength (\hyperref[endmtr]{End Matter}). Panel (b) shows the realization with the largest shift among the first 16. At a shared starting field between its two thresholds, $\phi_{\rm i}=6.0668$, the minus twin has a Hubble ball that inflates for at least $60.38$ e-folds everywhere, and the plus twin has none that reaches 60, at most $59.18$. The three grids lie on top of each other. The two universes have the same energy at every point and give opposite answers to whether this region inflates enough.

Panel (c) collects the threshold shift for all 36 realizations. It reaches $31\times10^{-3}\,\Mpl$, follows $\langle\C\rangle$ with a correlation of $0.97$ (95 per cent interval $0.95$ to $0.98$), and has the sign of $\langle\C\rangle$ in $34$ of the $36$ cases. The exceptions have $\langle\C\rangle$ of $-0.07$ and $0.78$, among the smallest in magnitude. A slope fitted to the first 16 realizations predicts the 20 later ones with a root-mean-square error of $3.8\times10^{-3}\,\Mpl$, against a root-mean-square shift of $13.1\times10^{-3}\,\Mpl$. The $48^3$ checks agree with $32^3$ simulations to within $1.0\times10^{-3}\,\Mpl$, matching later changes them by at most $4\times10^{-6}\,\Mpl$, and the correlation with $\langle\C\rangle$ stays at $0.83$ or above for every definition of the Hubble region we tried (\hyperref[endmtr]{End Matter}).

Figure~\ref{fig:alpha} shows how short plateaus magnify the effect, and how a cliff turns it into yes or no. \emph{The E-model $\alpha$-attractors} $V=3(1-\e^{-\beta\phi})^2$, $\beta=\sqrt{2/3\alpha}$ \cite{KalloshLinde2013,KalloshLindeRoest2013}, include Starobinsky inflation at $\alpha=1$ and have shorter plateaus as $\alpha$ decreases. Plateau models of this kind are favored by Planck and BICEP/Keck \cite{Planck2018X,BICEPKeck2021}, although ACT DR6 prefers a slightly larger spectral index \cite{ACTDR6Louis2025}. The head start of Fig.~\ref{fig:histories} is set high on the plateau and stays near $0.02\,\Mpl$ for every $\alpha$, but the remaining duration grows as $\e^{\beta\phi}$, so a steeper plateau multiplies it by $\e^{\beta|\Delta\phi|}$. Panel (a) shows exactly this: the central shift grows from $1.193$ e-folds at $\alpha=1$ to $37.9$ at $\alpha=0.001$. Panel (b) pushes this to a plateau that ends abruptly at $\phi\approx0.023$, for $\alpha=10^{-5}$. Starting both twins at $\phi_{\rm i}=0.76229$ and continuing them homogeneously from $t\Hinf=2$, the minus twin reaches 60 e-folds in $98$ per cent of the volume, while the plus twin stays below five e-folds in $22$ per cent, precisely where $\C$ is largest. At the center the twins reach $60$ and $2.0$ e-folds.

These durations come from the homogeneous continuation, which the inflating surroundings could fool, so we followed the plus twin over the edge with the full equations (\hyperref[endmtr]{End Matter}). Its central observer stops after $1.94$, $1.99$ and $1.98$ accelerated e-folds on three grids, against $2.0$ predicted, and $98$ per cent of the volume that has stopped by $t\Hinf=2.8$ lies where the continuation predicted. The central count converges across three grids; the fronts between falling and inflating regions do not, and resolving them would need mesh refinement.

\textit{\underline{Conclusions:}} Initial states that agree in every term of the Hamiltonian constraint at every point of a constant-mean-curvature slice need not inflate alike. Twin universes that differ only in the phase of their gravitational waves show this exactly: the phase moves energy between curvature and shear, which the energy budget does not see but the expansion does. In the primary pair it costs about one e-fold, on which two codes agree; in 36 random realizations it shifts the 60-e-fold threshold in step with $\langle\C\rangle$, for every definition of the Hubble region we tried; it grows on shorter plateaus; and on a cliff it leaves one central observer with 60 e-folds and the other with 2. The phase is a modest lever, worth raising the shear fraction from $0.55$ to $0.58$ on the Starobinsky plateau, but one the budget does not record. Studies of how inflation begins should specify it; $\C$ measures it on the initial slice.

Our results rest on periodic boxes of a few wavelengths, constant-mean-curvature data with uniform field and momentum, and a homogeneous continuation of the simulated start; the cliff's fronts would need mesh refinement, and redrawing the Hubble region changes the size of the shift but not its correlation with the phase (\hyperref[endmtr]{End Matter}). Natural next steps are broad spectra of many waves \cite{Zhang2026}, data with varying mean curvature or asymptotically flat boundaries \cite{Garfinkle2023,Brady2026}, and a possible imprint on large-scale features of the cosmic microwave background \cite{Contaldi2003,RamirezSchwarz2012,Cicoli2014,Mathews2015}.

\begin{acknowledgments}
\textit{\underline{Acknowledgments:}} We thank the developers of GRTeclyn and AMReX for making their codes publicly available. Work at the University of Notre Dame is supported by the U.S. Department of Energy under Nuclear Theory Grant DE-FG02-95-ER40934.
\end{acknowledgments}

\bibliography{references_checked}

\appendix*

\section*{End Matter}
\label{endmtr}
\textit{Twin data: } The tensor $T^{ij}$ of Eq.~\eqref{eq:twins} has mixed components $T^x{}_x=X$ and $T^{y,z}{}_{y,z}=-\tfrac12X\pm F$, with $F=\cos (ku)$ and $X=p(\cos^2(ku)-\tfrac12)$. The $F$ terms give the metric wave a rate of change with the same profile, and the sign in Eq.~\eqref{eq:twins} says whether its strain shrinks or grows; $X'=2P'F$ keeps $T^{ij}$ divergence-free. Two further waves live only in the extrinsic curvature: with $v=y-L/2$, $w=z-L/2$, $f=\eta\cos[k(u+v)+\theta_1]$ and $g=\eta\cos[k(u-w)-\theta_2]$,
\begin{equation}
T^{xz}=\e^{2P}f,\quad T^{xy}=-\e^{-2P}g,\quad T^{yz}=-\e^{2P}f-\e^{-2P}g .
\end{equation}
$T^{ij}$ is traceless and transverse on $\bar\gamma_{ij}$ (verified symbolically), $\bar R=-2P'^2$, and the Hamiltonian constraint
\begin{equation}
-8\bar D^2\psi+\bar R\,\psi+\bigl(6\Hi^2-\Pi_{\rm i}^2-2V_{\rm i}\bigr)\psi^5-b^2\,T_{ij}T^{ij}\,\psi^{-7}=0
\end{equation}
depends on $b^2$ only. The primary pair has $(\eta,\theta_1,\theta_2)=(0.24,0.35,0.62)$, $k/\Hi\simeq0.98$, $\Pi_{\rm i}=-2.7667$ and $b=2.5713$.

\textit{Codes: } GRTeclyn \cite{GRTeclyn}, the AMReX-based \cite{AMReX2019} successor of GRChombo \cite{GRChombo2015}, solves CCZ4 \cite{Alic2012} with fourth-order finite differences. The pseudo-spectral code evolves $(\gamma_{ij},K_{ij},\phi,\Pi)$ with Fourier derivatives and the filter $\e^{-36\kappa^{18}}$, $\kappa=|k_i|/k_{\rm Nyq}$ \cite{HouLi2007}, and solves the Lichnerowicz equation by Newton--Krylov iteration to residuals below $10^{-8}$ of $6\Hi^2$. Both take fourth-order Runge--Kutta steps $\Delta t=0.25\,\Delta x$. Both the spectral code and the analysis scripts were validated against GRTeclyn (Table~\ref{tab:conv}), against the Bianchi~I reference, reproduced with fourth-order convergence, and against Eq.~\eqref{eq:fourth}. Beyond $t_{\rm m}\Hinf\approx4$ the shift changes only in the fourth decimal, and at 27 observers near the center the codes agree to $5\times10^{-4}$.

\begin{table}[h]
\caption{Central observer of the primary pair at $t_{\rm m}\Hinf=2.8$; $\mathcal H_{\rm rms}$ is the Hamiltonian residual over $6\langle H^2\rangle$.}
\label{tab:conv}
\begin{ruledtabular}
\begin{tabular}{llcccc}
Code & Grid & $\widehat N_+$ & $\widehat N_-$ & $\dN$ & $\mathcal H_{\rm rms}$\\
\hline
GRTeclyn & $32^3$ & 59.8496 & 61.0447 & 1.1951 & $2.8\times10^{-3}$\\
         & $48^3$ & 59.8503 & 61.0453 & 1.1950 & $7.2\times10^{-4}$\\
         & $64^3$ & 59.8505 & 61.0456 & 1.1951 & $2.4\times10^{-4}$\\
Spectral & $24^3$ & 59.8506 & 61.0458 & 1.1952 & $3.4\times10^{-5}$\\
         & $32^3$ & 59.8507 & 61.0456 & 1.1949 & $3.5\times10^{-6}$\\
         & $48^3$ & 59.8507 & 61.0456 & 1.1949 & $1.9\times10^{-7}$\\
\end{tabular}
\end{ruledtabular}
\end{table}

\textit{Ensemble of Fig.~\ref{fig:threshold}(a): }Each member has $\bar\gamma=\exp h$, $h_{ij}=\sum_{n=1}^{6}p_ne^{(n)}_{ij}\cos(\mathbf k_n\!\cdot\mathbf x+\varphi_n)$, with $\mathbf k_n$ along the axes and face diagonals of the $L\Hinf=3.2$ box, $p_n|\mathbf k_n|=0.88$, and transverse polarizations and positions drawn once. Each wave's rate seed $e^{ij}_{(n)}\cos(\mathbf k_n\!\cdot\mathbf x+\varphi_n)$ is made traceless and then transverse on $\bar\gamma$ (residual $<2\times10^{-8}$), so $T=\sum_n\sigma_nT_n$ solves the constraints for any signs $\sigma_n=\pm1$; flipping all signs gives the twin. Members run on $24^3$ points to $t_{\rm m}\Hinf=4.4$ (residuals $<4\times10^{-6}$); $32^3$ points change them by at most $3\times10^{-4}$ e-folds.

\textit{Threshold: }Every grid point is an observer, matched at $t_{\rm m}\Hinf=6$. The ball $B(x_0)$ holds the points within proper distance $1/\Hi$ of $x_0$, measured along the coordinate segment in the initial metric, and $\widehat N_{\rm best}=\max_{x_0}\min_{B(x_0)}\widehat N$; its volume is within 6 per cent of $4\pi/3\Hi^3$. Waves are built as above, with six directions drawn from a fixed set of lattice vectors and random polarizations, positions and signs. The first 16 realizations used three starting fields bracketing both thresholds; since $\ln(\widehat N_{\rm best})$ is linear in $\phi_{\rm i}$ to $3\times10^{-6}$, the other 20 used two. No run was discarded, and residuals stay below $1.2\times10^{-7}$. Table~\ref{tab:thr} lists the ensembles. Fits through the origin give slopes of $(2.0$--$2.5)\times10^{-3}\,\Mpl\Hinf^{-3}$, and the overall correlation is $0.97$, with a 95 per cent bootstrap interval of $0.95$--$0.98$.

\begin{table}[htbp]
\caption{Threshold ensembles. Waves are long (directions from the nine shortest lattice vectors) or short ($|\mathbf m|^2=3,4$). Max: largest $|\Delta\phi_{60}|$ in $10^{-3}\Mpl$; \textbf{$\mathbf r$: correlation with $\langle\C\rangle$}; sign: realizations in which $\Delta\phi_{60}$ has the sign of $\langle\C\rangle$.}
\label{tab:thr}
\begin{ruledtabular}
\begin{tabular}{lcccc}
Box $L\Hinf$, waves, grid & $N$ & max & $r$ & sign\\
\hline
$3.2$, long, $32^3$ & 14 & 30.8 & 0.98 & 13/14\\
$4.8$, long, $32^3$ & 14 & 25.6 & 0.98 & 13/14\\
$6.4$, long, $40^3$ & 4 & 13.6 & 0.71 & 4/4\\
$4.8$, short, $32^3$ & 4 & 25.1 & 0.99 & 4/4\\
\hline
All & 36 & 30.8 & 0.97 & 34/36\\
\end{tabular}
\end{ruledtabular}
\end{table}

For three realizations, $24^3$, $32^3$ and $48^3$ points give shifts of $(11.1, 12.9, 12.3)$, $(24.4, 25.6, 26.3)$ and $(1.0, -0.3, -1.3)\times10^{-3}\,\Mpl$, with residuals up to $2.3\times10^{-7}$, $1.6\times10^{-8}$ and $3.7\times10^{-10}$. Continuing Fig.~\ref{fig:threshold}(b) to $t\Hinf=12$ changes $\widehat N_{\rm best}$ by less than $10^{-4}$; at $t_{\rm m}$ the central gradient energy is below $3\times10^{-9}V$ and the shear below $2\times10^{-11}\,6H^2$.

Table~\ref{tab:region} redraws the region. Geodesic distances are at most $3.6$ per cent shorter than segment lengths (180 sampled pairs), so a segment radius of $1.05/\Hi$ bounds the geodesic ball. The size of the shift depends on the region; its correlation with $\langle\C\rangle$ does not. Sign errors occur only for $|\langle\C\rangle|\leq1.1$, except with one fixed center, which suits neither twin. Coordinate balls, our earlier choice, reach proper radii from about $0.5$ to $3/\Hi$ in the anisotropic metric.

\begin{table}[h]
\caption{Other Hubble regions. Size: median ratio of $\Delta\phi_{60}$ to the proper-ball value; $r$ and sign as in Table~\ref{tab:thr}. Ellipsoids are prolate with axis ratio 2 and equal volume (worst of three orientations).}
\label{tab:region}
\begin{ruledtabular}
\begin{tabular}{lccc}
Region & size & $r$ & sign\\
\hline
Proper ball, radius $1/\Hi$ & 1 & 0.97 & 34/36\\
Geodesic bound, $1.05/\Hi$ & 1.03 & 0.96 & 33/36\\
Radius $0.75/\Hi$ & 0.81 & 0.93 & 32/36\\
Radius $1.25/\Hi$ & 1.17 & 0.97 & 35/36\\
Ellipsoid & 0.99 & 0.97 & 7/8\\
Median center & 1.94 & 0.99 & 32/36\\
One fixed center & 0.97 & 0.83 & 31/36\\
Coordinate ball & 0.83 & 0.96 & 14/16\\
\end{tabular}
\end{ruledtabular}
\end{table}

\textit{Short plateaus and the cliff: } At the center of the primary pair the shift is $1.193$, $3.1$, $9.9$, $19.3$ and $37.9$ e-folds for $\alpha=1$, $0.1$, $0.01$, $0.003$ and $0.001$; at $\alpha=0.001$, $\widehat N_-/\widehat N_+=1.60$ against $\e^{\beta|\Delta\phi|}=1.65$, and $24^3$ to $48^3$ points agree to $0.03$ e-folds. On the cliff plateau, $\beta\approx258$, the match is at $t_{\rm m}\Hinf=2$, before any region of the plus twin reaches the edge. $24^3$, $32^3$ and $40^3$ points give $\widehat N_+=2.06$, $2.05$, $2.04$ and $\widehat N_-=60.01$, $59.93$, $59.92$ at the center, and plus-twin failure fractions of $22.0$, $22.4$ and $22.7$ per cent. To follow the plus twin over the edge we take steps of $0.002/\Hinf$ and continue $V$ below $V=1.2$ ($\epsilon_V>10^4$) by a quadratic bowl; an observer whose acceleration has ended has its accelerated e-folds counted directly. The central observer stops by $t\Hinf=2.4$ with $1.94$, $1.99$ and $1.98$ e-folds on $32^3$, $48^3$ and $64^3$ points. The fronts do not converge: by $t\Hinf=2.8$, $4.4$, $4.4$ and $5.1$ per cent of the volume has stopped ($0.28$, $0.05$ and $0.09$ per cent outside the predicted region), and the Hamiltonian residual reaches $8.6\times10^{-2}$ at the walls, which would need mesh refinement.

\end{document}